\documentclass[twoside,11pt]{article}

\usepackage{graphicx}

\usepackage{amssymb}
\usepackage{amsmath}
\usepackage{amsfonts}
\usepackage{wasysym}
\usepackage{revsymb}
\usepackage{amsbsy}
\usepackage{bm}

\usepackage{titlesec}

\usepackage{cite}

\titleformat*{\section}{\bfseries}
\titleformat*{\subsection}{\bfseries}

\begin{document}           % End of preamble and beginning of text.

\title{\Large 
From quantum to classical evolution of the early universe}
\author{V.E. Kuzmichev, V.V. Kuzmichev\\[0.5cm]
\itshape Bogolyubov Institute for Theoretical Physics,\\
\itshape National Academy of Sciences of Ukraine, Kyiv, 03143 Ukraine}

\date{}

\maketitle

\begin{abstract}
\noindent
Condition under which a quantum cosmological system can be described in terms of general relativity is studied.
Taking the Friedmann--Robertson--Walker 
universe as an example, it is shown that the equations of quantum geometrodynamics for the minisuperspace model can be exactly reduced to a modified 
Hamilton--Jacobi equation with a quantum potential for the momentum field expressed as a function of the scale factor. When the quantum potential vanishes, the 
modified equation reduces to the classical Hamilton--Jacobi equation, which leads to the Einstein--Friedmann 
equations. From the condition of vanishing quantum potential, a non-linear differential equation for the momentum field follows. Particular and general solutions to 
this equation are found. Explicit expressions are derived for the energy densities that generate the corresponding momentum fields. It is shown that, for a bounded 
domain of the scale factor, the energy density can be expressed as the sum of relativistic (radiation) and non-relativistic matter (dust), with an additional 
contribution from various types of exotic matter (string-like matter, domain-wall-like matter, cosmological constant, phantom-energy components).
\end{abstract}


\section{Introduction}
\label{sec:1}
According to current understanding, our universe is currently classified as a classical physical system described by the equations of general relativity.
On the other hand, the standard cosmological model -- which incorporates the Big Bang scenario as an integral part -- suggests that, in the course of its 
evolution, the universe must have gone through a stage in which quantum laws were the determining factors. With this approach, the problem arises of 
adequately describing the shift from the quantum stage of the universe's evolution to its current classical stage. That is, it is necessary to properly 
describe the transition from the equations of quantum gravity (whatever that may mean -- for example, from Wheeler-DeWitt-type equations of quantum 
geometrodynamics) to the equations of Einstein’s general relativity. 

A similar problem arises in the transition from quantum mechanics to classical mechanics, provided that the contribution of gravity to the processes under 
study is negligible \cite{Ros86,tHo}. The passage from a quantum description to a classical one is usually based on the supposition that the terms in the expansion 
of the wave function in powers of $\hbar^{2}$ are small. The series that emerges thereby is asymptotic and, for specific applications, may be truncated at a certain 
term. This method can be employed when considering a problem whose solution is regarded as, if not known, then at least controllable by data from an experiment 
carried out by an external observer.

In cosmology, the observer is included in the body of the universe, data about the surrounding world are continuously updated as astrophysical 
instruments improve, and, moreover, the earliest phase of the universe’s evolution cannot be observed directly, and 
therefore the data from astrophysical observations cannot serve as a sufficient guideline. In particular, it becomes 
necessary to introduce hypothetical components into the matter-energy density that describe the inflationary era, 
dark matter, dark energy, fluctuations in the cosmic microwave background, and so on.

There may be another way of approaching the problem of the transition from a quantum to a classical description. One possible option is the hypothesis that all quantum 
corrections cancel each other out at a certain stage in the evolution of the physical system \cite{K21}. Strictly speaking, this requirement is not sufficient to establish the passage from quantum to classical theory. However, this makes it possible to determine the conditions under which a quantum system can be described using classical quantities. The interaction potential that arises in such an approach 
has interesting properties (for details, see the article cited above). In the present paper, this hypothesis is applied to cosmological problems.  
It is reasonable to choose the simplest cosmological model that allows for a complete analytical solution and a clear interpretation of the 
results. The model with finite degrees of freedom can provide a sound framework for addressing the transition from the quantum to the classical 
realm. 

In the following, the homogeneous and isotropic cosmological system (universe), whose geometry is determined by the 
Robertson--Walker line element, is considered. The basic equations of the model are given in Sect.~\ref{sec:2}. Section \ref{sec:3} presents a Dirac's scheme of 
canonical quantization applied to the problem under consideration. The basic equation of quantum geometrodynamics for the minisuperspace model is reduced to 
a modified Hamilton--Jacobi equation with a quantum potential in Sect.~\ref{sec:4.1}. From the condition of vanishing quantum potential, it follows a non-linear 
differential equation for the momentum field as a function of the scale factor (Sect.~\ref{sec:4.2}). Explicit expressions are derived for energy densities that 
generate momentum fields which completely cancel out the quantum potential. It is shown that, in limiting cases, the general expression for the energy density 
contains two terms: the first describes a barotropic fluid with a specific equation of state (radiation and an effective ultra-stiff matter component, respectively), 
whereas the second is determined by the spatial curvature. The evolution of the scale factor for the energy densities corresponding to the solution of the equation 
for the momentum field that eliminates the contribution of quantum effects, and the corresponding action functional, are found in Sects.~\ref{sec:4.3} 
and \ref{sec:4.4} respectively. The results obtained are summarised briefly in Sect.~\ref{sec:5}.

\section{Classical theory}
\label{sec:2}
The dynamics of the homogeneous and isotropic universe with a perfect fluid distribution of matter is described by the Eistein--Friedmann equation \cite{Lan75}
\begin{equation}\label{1}
\left(\frac{d a}{d \eta} \right)^{2} = \frac{8 \pi G}{3 c^{4}} \rho a^{4} - \kappa a^{2},
\end{equation}
where $a$ is the scale factor given in conformal time $\eta$ introduced through a coordinate transformation of standard cosmic time $t$ as $c dt = a d \eta$, 
$\rho$ is the energy density of a perfect fluid, and $\kappa = +1, 0, -1$ is curvature parameter.

This equation is a constraint equation in general relativity, since it imposes restrictions on the acceptable initial data, so that the time derivative of the scale factor cannot be specified freely. In canonical (ADM) formalism \cite{ADM62}, equation (\ref{1}) is equivalent to the Hamiltonian constraint equation
\begin{equation}\label{2}
\mathcal{H} = 0,
\end{equation}
where
\begin{equation}\label{3}
\mathcal{H} = -\frac{3 \pi c^{4}}{4G}\left[\left(\frac{2 G}{3 \pi c^{3}} \right)^{2} \pi_{a}^{2} - \frac{8 \pi G}{3 c^{4}} \rho a^{4} + \kappa a^{2} \right]
\end{equation}
is the Hamiltonian with respect to the conformal time $\eta$, and $\pi_{a} = - \frac{3 \pi c^{2}}{2 G} \frac{da}{d\eta}$ is the momentum conjugate to $a$.

\section{Quantization}
\label{sec:3}
Following Dirac's scheme of canonical quantization \cite{D58}, the classical Hamiltonian constraint (\ref{2}) is promoted to an operator acting on the 
wave function $\Psi$
\begin{equation}\label{4}
\hat{\mathcal{H}}\Psi = 0,
\end{equation}
and the classical variables are mapped to Hermitian operators as
\begin{equation}\label{5}
a \mapsto \hat{a} = a, \quad \pi_{a} \mapsto \hat{\pi}_{a} = - i \hbar\, \partial_{a},
\end{equation}
so that the Hamiltonian operator takes the form
\begin{equation}\label{6}
\hat{\mathcal{H}} = -\frac{3 \pi c^{4}}{4G}\left[- \left(\frac{2 G}{3 \pi c^{3}} \right)^{2} \hbar^{2} \,\partial_{a}^{2} - \frac{8 \pi G}{3 c^{4}} \rho a^{4} + \kappa a^{2}\right].
\end{equation}
Equation (\ref{4}) is reduced to
\begin{equation}\label{7}
\left[- \left(\frac{2 G}{3 \pi c^{3}} \right)^{2} \hbar^{2} \,\partial_{a}^{2} - \frac{8 \pi G}{3 c^{4}} \rho a^{4} + \kappa a^{2} \right] \Psi = 0,
\end{equation}
and it can be viewed as the Schr\"{o}dinger equation for a system with zero total energy.

\section{Basic equations}
\label{sec:4}
\subsection{Madelung--Bohm formalism}
\label{sec:4.1}
To establish a connection between classical and quantum theory, it is helpful to employ the Madelung--Bohm formalism which allows one to transform the 
quantum-mechanical equations into hydrodynamic equations with a quantum addition \cite{Ma27,B52,K25}.
In this formalism the wave function $\Psi $ is represented in the polar form
\begin{equation}\label{8}
\Psi (a) = A(a)\,e^{\frac{i}{\hbar} S(a)},
\end{equation}
where the amplitude $A(a)$ and the phase $S(a)$ are real functions. As a result, Eq.~(\ref{7}) reduces to two equations
\begin{equation}\label{9}
\left(\frac{2 G}{3 \pi c^{3}} \right)^{2} \left(\partial_{a} S \right)^{2} - \frac{8 \pi G}{3 c^{4}} \rho a^{4} + \kappa a^{2} - 
\hbar^{2} \left(\frac{2 G}{3 \pi c^{3}} \right)^{2} \frac{\partial_{a}^{2} A}{A} = 0,
\end{equation}
\begin{equation}\label{10}
\partial_{a}\left(A^{2} \partial_{a} S \right) = 0.
\end{equation}
The last term in  Eq.~(\ref{9}) is proportional to $\hbar^{2}$, describes quantum effects, and is known as the quantum Bohm potential \cite{B52}.
Solving Eq.~(\ref{10}) yields an amplitude $A$ in the form
\begin{equation}\label{11}
A = \frac{const}{\sqrt{\partial_{a} S}}.
\end{equation}
Substituting (\ref{11}) into Eq.~(\ref{9}) gives
\begin{equation}\label{12}
\left(\frac{2 G}{3 \pi c^{3}} \right)^{2} p^{2} - \frac{8 \pi G}{3 c^{4}} \rho a^{4} + \kappa a^{2} - 
\hbar^{2} \left(\frac{2 G \hbar}{3 \pi c^{3}} \right)^{2} Q = 0,
\end{equation}
where the following notations are introduced
\begin{equation}\label{13}
p \equiv \partial_{a} S, \quad Q \equiv \frac{3}{4} \left(\frac{\partial_{a} p}{p} \right)^{2} - \frac{1}{2} \frac{\partial_{a}^{2} p}{p}.
\end{equation}

Equation (\ref{12}) is a modified Hamilton--Jacobi equation expressed in terms of the momentum field $p(a)$.
In order to solve Eq.~(\ref{12}) (or, equivalently, Eq.~(\ref{9})), one would need to specify a particular form of energy density and spatial curvature.
Notably, in the case of a closed isotropic model of the universe filled with dust, Eq.~(\ref{9}) has an exact analytical solution \cite{K13}, while the equation itself is 
reduced to the equation of the Einstein--Cartan theory of gravity with torsion for the Friedmann--Robertson--Walker universe. Moreover, the quantum 
contribution to the energy density can be recognized as a perfect incompressible fluid every element of which can be interpreted as a particle with spin (the 
so-called Weyssenhoff fluid \cite{W47}).

\subsection{Vanishing quantum potential}
\label{sec:4.2}
The transition from quantum geometrodynamics to general relativity can be described as a passage to the formal limit $\hbar \rightarrow 0$ 
(compare this to the transition from quantum theory to classical mechanics in Refs.~\cite{Mes,LL}). The standard method for solving equations similar to 
Eq.~(\ref{9}) involves expanding the quantum contribution into a series in $\hbar^{2}$. The resulting series is asymptotic. 
The term at which this series can be truncated is determined by the conditions of the problem under consideration. 

This paper considers the situation, where the quantum potential $Q$ strictly vanishes, without any assumption of the smallness of $\hbar^{2}$.
Introduce a specific momentum field $p_{0}(a)$, such that the functional $Q[p]$ acting on this particular field vanishes, $Q[p_{0}] = 0$ for all $a$. 
An explicit form of such a momentum field $p_{0}(a)$ can be found by solving a nonlinear differential equation
\begin{equation}\label{14}
\frac{3}{2} \left(\partial_{a} p_{0}\right)^{2} - p_{0}\, \partial_{a}^{2} p_{0} = 0.
\end{equation}
In this case, Eq.~(\ref{12}) reduces to an equation of general relativity
\begin{equation}\label{15}
\left(\frac{2 G}{3 \pi c^{3}} \right)^{2} p_{0}^{2} - \frac{8 \pi G}{3 c^{4}} \rho a^{4} + \kappa a^{2} = 0
\end{equation}
and quantum effects (quantum potential) completely vanish.

For Eq.~(\ref{14}), two particular solutions and one general solution can be written. Consider the first particular solution in the form
\begin{equation}\label{16}
p_{0} = \frac{\hbar}{l_{*}} c_{1},
\end{equation}
where $c_{1}$ is a dimensionless constant, and $l_{*}$ is some characteristic length that defines the physical scale of phenomenon under consideration. 
For the small scales at which the effects of quantum gravity manifest themselves, $l_{*}$ can be taken equal to the Planck length 
$l_{P} = \sqrt{\frac{G \hbar}{c^{3}}}$.

From Eq.~(\ref{15}), one finds the energy density that generates such a momentum field
\begin{equation}\label{17}
\rho = \left[\frac{c_{1}^{2}}{6 \pi^{3}} \frac{\hbar c}{a^{4}} + \frac{3 c^{4}}{8 \pi G} \frac{\kappa}{a^{2}} \right].
\end{equation}
The first term represents the energy density of relativistic matter (radiation), while the second term is purely geometric in nature and arises from the presence of a 
term involving spatial curvature in Eq.~(\ref{1}).

The second particular solution to Eq.~(\ref{14}) can be written as
\begin{equation}\label{18}
p_{0} = \hbar\, l_{*}\, \frac{c_{2}}{a^{2}},
\end{equation}
where $c_{2}$ is another dimensionless constant.

The energy density that generates the momentum field (\ref{18}) is
\begin{equation}\label{19}
\rho = \left[\frac{c_{2}^{2}}{6 \pi^{3}}\, l_{*}^{4}\, \frac{\hbar c}{a^{8}} + \frac{3 c^{4}}{8 \pi G} \frac{\kappa}{a^{2}} \right].
\end{equation}
The first term corresponds the energy density of a barotropic fluid with an equation-of-state parameter $w = \frac{5}{3}$ and describes a stiff-like (super-stiff) fluid, 
and the second term is again of a purely geometric origin. The energy-density contribution proportional to $a^{-8}$ has been considered within the broader field of research on modified gravity and non-standard cosmological matter models (see, e.g., Refs.~\cite{Mar10,Bar16}).

The general solution to Eq.~(\ref{14}) is given by
\begin{equation}\label{20}
p_{0} = \frac{\hbar}{l_{*}} \frac{c_{1}}{\left(1 \pm \sqrt{\frac{c_{1}}{c_{2}}} \frac{a}{l_{*}} \right)^{2}},
\end{equation}
where $c_{1}$ and $c_{2}$ are dimensionless constants as above.

The momentum field (\ref{20}) is assured by the energy density
\begin{equation}\label{21}
\rho = \frac{1}{6 \pi^{3}}\,\frac{c_{1}^{2}}{\left(1 \pm \sqrt{\frac{c_{1}}{c_{2}}} \frac{a}{l_{*}}\right)^{4}} \, 
\frac{\hbar c}{a^{4}} + \frac{3 c^{4}}{8 \pi G} \frac{\kappa}{a^{2}}.
\end{equation}
In limiting cases $\sqrt{\frac{c_{1}}{c_{2}}} a \ll l_{*}$ or $\sqrt{\frac{c_{1}}{c_{2}}} a \gg l_{*}$, 
this energy density reduces to Eq.~(\ref{17}) or (\ref{19}), respectively.

Expression (\ref{21}) can be expanded into a series in a small parameter $\frac{c_{1}}{c_{2}} \left(\frac{a}{l_{*}} \right)^{2} < 1$. 
Considering only the first-order term in the small parameter gives
\begin{equation}\label{22}
\rho = \frac{\hbar c}{6 \pi^{3}} c_{1}^{2} \left[\frac{1}{a^{4}} \pm \frac{4}{l_{*}} \sqrt{\frac{c_{1}}{c_{2}}} \frac{1}{a^{3}} + \ldots \right]
+ \frac{3 c^{4}}{8 \pi G} \frac{\kappa}{a^{2}}.
\end{equation}
The first term describes relativistic matter, while the second term describes non-relativistic matter (for the plus sign) or exotic matter with negative 
energy density, which generates gravitational repulsion (for the minus sign). This expression can be rewritten in a compact and clearly understandable form
\begin{equation}\label{23}
\rho = \frac{E}{a^{4}} \pm \frac{3}{4 \pi} \frac{M c^{2}}{a^{3}} + \ldots + \frac{3 c^{4}}{8 \pi G} \frac{\kappa}{a^{2}},
\end{equation}
where $E = \frac{\hbar c}{6 \pi^{3}} c_{1}^{2}$, $M = \lambda m_{P}$, $\lambda = 2 \left(\frac{2}{3 \pi}\right)^{2} c_{1}^{2} \sqrt{\frac{c_{1}}{c_{2}}}$. Here
$m_{P} = \sqrt{\frac{\hbar c}{G}}$ is the Planck mass, and $l_{*} = l_{P} = \sqrt{\frac{G \hbar}{c^{3}}}$ is taken. The subsequent terms in expansion (\ref{22}) can be linked to the energy densities for string-like matter (curvature-like scaling) $\sim a^{-2}$,  domain-wall-like matter $\sim a^{-1}$, cosmological constant, and phantom-energy components with the equation-of-state parameter $w < -1$.

\subsection{Scale factor}
\label{sec:4.3}
Let's turn back to the Friedmann equation (\ref{1}), where the energy density is described by one of the expressions (\ref{17}), (\ref{19}), or (\ref{21}). 
As is easy to see, in all three of these cases, the contribution from spatial curvature drops out.

For the energy density (\ref{17}) the solution to Eq.~(\ref{1}) is
\begin{equation}\label{24}
a (\eta) = a(\eta_{0}) \pm \frac{2}{3 \pi}\, l_{*}\, c_{1} \left(\eta - \eta_{0} \right),
\end{equation}
where $\eta_{0}$ is some initial value of conformal time, and the plus-minus sign has been kept to represent visually both an expanding and a contracting 
universe for $\eta > \eta_{0}$.

The solution to Eq.~(\ref{1}) for the energy density (\ref{19}) has the following form
\begin{equation}\label{25}
a (\eta) = \left[a^{3}(\eta_{0}) \pm \frac{2}{\pi}\, l_{*}^{3}\, c_{2} \left(\eta - \eta_{0} \right) \right]^{1/3}.
\end{equation}

For the most general expression of the energy density (\ref{21}), the evolution of the universe is described by the following cosmic scale factor
\begin{equation}\label{26}
a (\eta) = \left[\left(a (\eta_{0}) \pm l_{*} \sqrt{\frac{c_{2}}{c_{1}}} \right)^{3} \pm \frac{2}{\pi}\, l_{*}^{3}\,c_{2} (\eta - \eta_{0}) \right]^{1/3} 
\mp l_{*} \sqrt{\frac{c_{2}}{c_{1}}}, 
\quad \mbox{if} \quad \frac{1}{\sqrt{c_{2}}} \neq 0.
\end{equation}
If $\frac{1}{\sqrt{c_{2}}} = 0$, the solution to Eq.~(\ref{1}) takes the form (\ref{24}).

\subsection{Action functional}
\label{sec:4.4}
From the equation $p = \partial_{a} S$, one can restore the form of the action $S$ for the momentum field $p = p_{0}$. For $p_{0}$ (\ref{20}) simple calculations 
yield
\begin{equation}\label{27}
S(a) - S(a_{in}) = - \hbar l_{*} \sqrt{c_{1} c_{2}} \left[\frac{1}{l_{*} \pm \sqrt{\frac{c_{1}}{c_{2}}} a} - \frac{1}{l_{*} \pm \sqrt{\frac{c_{1}}{c_{2}}} a_{in}} \right],
\end{equation}
where $a_{in}$ is some initial value of the scale factor.

\section{Conclusion}
\label{sec:5}
In this paper, the implications of the hypothesis that quantum effects may cancel each other out at a certain stage in the evolution of the universe are analysed. 
This permits the description of the universe using classical quantities (such as energy density and the scale factor). It has been found that this assumption leads to 
reasonable results regarding the form of the energy density. The conclusions obtained can be viewed from a different perspective. Namely, instead of specifying 
the energy density \textit{ad hoc} for the cosmological equations, one can derive the form of the energy density based on the fundamental assumption that the 
energy density observed in the universe is the outcome of the mutual compensation of quantum effects at a certain stage in the universe’s evolution. Using a 
specific example of an exactly solvable minisuperspace model, it is shown that, for a cosmological realm bounded by a finite scale factor, the energy density can 
be reduced to the sum of relativistic (radiation) and non-relativistic matter (dust), with an additional contribution from various types of exotic matter (string-like 
matter, domain-wall-like matter, cosmological constant, phantom-energy components).

\end{document}